\documentclass[a4paper,11pt]{article}
\usepackage{a4wide}
\usepackage[utf8]{inputenc}
\usepackage[T1]{fontenc}
\usepackage{amsmath,amssymb,amsthm}
\usepackage{enumitem}
\usepackage{booktabs}
\usepackage{graphicx}
\usepackage{microtype}
\usepackage[hidelinks]{hyperref}
\usepackage[nameinlink,capitalise]{cleveref}

\newtheorem{theorem}{Theorem}
\newtheorem{lemma}[theorem]{Lemma}
\newtheorem{corollary}[theorem]{Corollary}
\newtheorem{remark}[theorem]{Remark}
\theoremstyle{remark}
\newtheorem*{example}{Example}
\newtheorem*{fact}{Fact}

\DeclareMathOperator{\MUS}{MUS}
\DeclareMathOperator{\PLCP}{PLCP}
\DeclareMathOperator{\SA}{SA}
\DeclareMathOperator{\ISA}{ISA}
\DeclareMathOperator{\BWT}{BWT}
\DeclareMathOperator{\LCE}{LCE}
\DeclareMathOperator{\LCP}{LCP}
\DeclareMathOperator{\LF}{LF}
\DeclareMathOperator{\FL}{FL}
\DeclareMathOperator{\rev}{rev}
\newcommand{\PhiInv}{\Phi^{-1}}
\newcommand{\Unique}{\mathsf{Unique}}
\newcommand{\deltaspace}[1]{\mathcal{S}_{\delta}(#1)}
\newcommand{\str}[1]{\texttt{#1}}

\title{Monotone Enumeration of Minimal Unique Substrings in Compressed Space}
\author{Tomohiro I \and Dominik K\"oppl}
\date{}

\begin{document}
\maketitle

\begin{abstract}
We study the computation of minimal unique substrings (MUSs) of a text, where a MUS occurs exactly once in the text while all its proper substrings repeat.
To this end, we introduce a generic framework, called \emph{staircase framework}, that performs a sweep-line over the text.
We express the staircase framework in terms of the run-length compressed Burrows--Wheeler transform (RLBWT) with $r$ characters runs,
a uniqueness oracle using query time $t_U$ and space $s_U$, and the $\delta$-index, which allows us to obtain various time-space tradeoffs, namely
$O(r\log^4 n)$ time and $O(r)$ space,
$O((k+1)t_U\log n)$ time and $O(s_U)$ space, or
$O((k+1)\log^{4+\varepsilon} n)$ time in $\delta$-optimal space, 
where $k$ is the number of MUSs.
As an application, we compute net occurrences from the MUS stream with constant additional work per output.
As a side product, we show how to augment the RLBWT with suffix array and LCP samples at the run boundaries in $O(r \log^4 n)$ time.
\end{abstract}

\section{Introduction}

A substring of a text $T$ is \emph{unique} if it occurs exactly once in $T$, and \emph{repeating} otherwise.
A \emph{minimal unique substring} (MUS) is a unique substring whose proper substrings are all repeating.
For example, \str{sis} is a MUS of \str{mississippi}: it occurs only once, whereas \str{si} and \str{is} occur twice.
We study how to enumerate all MUSs of a highly repetitive text $T$ of length $n$ when the available space is proportional to the size of a compressed representation of $T$ rather than to $n$.

MUSs were introduced by Ilie and Smyth~\cite{IlieSmyth2011}; related shortest-unique-substring (SUS) queries were studied by Hu, Pei, and Tao~\cite{HuPeiTao2014} and Mieno et al.~\cite{MienoEtAl2016,MienoEtAl2019}.
Let $r$ be the number of runs in the Burrows--Wheeler transform (BWT) of $T$.
The r-enum framework of Nishimoto and Tabei~\cite{NishimotoTabei2021} enumerates characteristic substrings in $O(r)$ working words but requires $O(n\log\log(n/r))$ traversal time.
Kimura and I~\cite{KimuraI2026} reduced this to $O(n)$ and proved $k=|\MUS(T)|<2r$.

Sanaullah, Zhi, and Zhang~\cite[Lemmas~2 and~6]{SanaullahZhiZhang2025} give $O(r)$ text-ordered samples for predecessor- and successor-neighbor PLCP values, each decreasing by one between breakpoints.
Fischer~\cite{Fischer2026} uses related irreducible PLCP values for substring complexity.
The classical endpoint-jump criterion for MUSs goes back to Ilie and Smyth~\cite[Figure~12]{IlieSmyth2011}.
Our algorithm merges the two sample partitions: the SUS endpoint $R(i)$ is constant on each refined interval, and MUSs start immediately before its strict increases (\cref{thm:main}).
The resulting $O(r)$-time enumeration uses no reversed-text index.
We also construct the samples from the bare RLBWT in deterministic $O(r\log^4 n)$ time and $O(r)$ space (\cref{thm:rlbwt-preprocess}).
The generic staircase formulation supplies the grammar and $\delta$-space tradeoffs (\cref{sec:tradeoffs}).
\Cref{table:comparison} summarizes the enumeration bounds.

\begin{table}
  \caption{Realizations computing all MUSs of a text $T$ in compressed space.
   $k=|\MUS(T)|$.
  }
  \label{table:comparison}
  \begin{center}
  \begin{tabular}{@{}lll@{}}
  \toprule
  method & index space & enumeration after preprocessing\\
  \midrule
  RLBWT + sampled PLCP (\cref{thm:main}) & $O(r)$ & $O(r+k)=O(r)$\\
  RLBWT (\cref{thm:rlbwt-preprocess}) & $O(r)$ & $O(r \log^4 n)$\\
  uniqueness oracle (\cref{cor:g-enum}) & $O(s_U)$ & $O((k+1)t_U\log n)$\\
  $\delta$-optimal (\cref{cor:delta}) & $O(\deltaspace{T})$ & $O((k+1)\log^{4+\varepsilon}n)$\\
  recompression grammar (\cref{thm:rlslp-enum}) & $O(g_{\rm rl}+h)$ & $O\bigl(h\log n\sum_{M\in\MUS(T)}\lceil n/|M|\rceil\bigr)$\\
  \bottomrule
  \end{tabular}
  \end{center}
\end{table}

The sampled-PLCP method need not dominate when a grammar or $\delta$-optimal index is smaller, or when $k$ is much smaller than $r$.

\section{Preliminaries}\label{sec:prelim}

We work in the word RAM model with words of $\Theta(\log n)$ bits and measure space in words.
\Cref{app:notation} lists all symbols used in this paper.

\paragraph{Strings and uniqueness.}
Let $T=T[1..n]$ be a string over an ordered alphabet of size $\sigma\le n^{O(1)}$.
We assume that $T$ ends with an end-marker $T[n]=\$$ that occurs nowhere else in~$T$ and is smaller than every other letter.
Appending $\$$ to a text keeps all its MUSs and adds exactly one, namely $\$$ itself: every longer fragment containing $\$$ properly contains the unique fragment~$\$$.
For $1\le i\le j+1\le n+1$, a \emph{fragment} $T[i..j]$ specifies a substring and its position; it is empty if $j=i-1$.
An \emph{occurrence} of a string $P$ is a fragment whose string is $P$.

We identify a fragment with its interval $[i..j]$ of positions, and say that $[i..j]$ \emph{contains} $[i'..j']$ if $i\le i'$ and $j'\le j$.
A fragment is \emph{unique} if its string occurs in $T$ exactly once, and \emph{repeating} otherwise; the empty fragment is repeating, because the empty string occurs $n+1\ge 2$ times.
A fragment $T[s..e]$ is a \emph{minimal unique substring} (MUS) if it is unique and every fragment it properly contains is repeating.
We write $\MUS(T)$ for the set of MUS intervals and $k=|\MUS(T)|$.

\begin{example}
Throughout, $T=\str{mississippi\$}$ with $n=12$.
Its $k=6$ MUSs are $\str{m}=T[1..1]$, $\str{sis}=T[4..6]$, $\str{ip}=T[8..9]$, $\str{pp}=T[9..10]$, $\str{pi}=T[10..11]$, and $\str{\$}=T[12..12]$.
\end{example}

\begin{fact}\label{fact:unique}
Every fragment containing a unique fragment is unique.
By contraposition, every fragment contained in a repeating fragment is repeating.
\end{fact}
The fact follows because occurrence counts cannot increase under extension.

\paragraph{Suffix arrays and PLCP.}
The suffix array $\SA[1..n]$ lists the starting positions of the suffixes of $T$ in lexicographic order, so that $\SA[1]=n$, and its inverse $\ISA$ gives the rank $\ISA[i]$ of the suffix $T[i..]$.
For positions $i,j$, $\LCE(i,j)$ denotes the length of the \emph{longest common extension} of $T[i..]$ and $T[j..]$ to the right (also known as longest common prefix).
Let $\Phi(i)$ be the starting position of the lexicographic predecessor of $T[i..]$ and $\PhiInv(i)$ that of its lexicographic successor, wrapping around cyclically from the smallest to the largest suffix.
The \emph{permuted longest-common-prefix array} is
$\PLCP[i]=\LCE(i,\Phi(i))$,
the number of letters that $T[i..]$ shares with the suffix immediately before it in sorted order.
Since $i$ is the predecessor of $\PhiInv(i)$, the value $\PLCP[\PhiInv(i)]=\LCE(i,\PhiInv(i))$ is the number of letters that $T[i..]$ shares with the suffix immediately after it.
For $i\in[1..n]$, we therefore define
\begin{equation}\label{eq:D}
  D_T(i):=\max\left(\PLCP[i],\PLCP[\PhiInv(i)]\right),
\end{equation}
the longest common prefix of $T[i..]$ with either of its two lexicographic neighbors.
The cyclic wrap-around is harmless: it can only make $\$$ a neighbor, and $\$$ shares no prefix with any other suffix.
Let $\rev(T)=T[n-1]T[n-2]\cdots T[1]\,\$$ denote the reversed text, again terminated by~$\$$.

\paragraph{BWT runs.}
The Burrows--Wheeler transform of $T$ is $\BWT[q]=T[\SA[q]-1]$ for $q\in[1..n]$, where $T[0]$ is read as $T[n]=\$$; it lists the letter preceding each suffix, in the lexicographic order of the suffixes.
A \emph{run} is a maximal block of equal consecutive BWT letters.
We denote by $r$ the number of runs in $\BWT(T)$.
For example, $\BWT(\str{mississippi\$})=\str{ipssm\$pissii}$ has $r=9$ runs.

\paragraph{The measure $\delta$.}
For the $\delta$ tradeoff, let $\delta(T)$ be the maximum, over all lengths $\ell$, of the number of distinct length-$\ell$ substrings of $T$ divided by~$\ell$:
\[
  \delta(T):=\max_{\ell \in [1..n]}\frac{|\{T[i..i+\ell-1] : i\in[1..n-\ell+1]\}|}{\ell}.
\]

We abbreviate the space bound of Kempa and Kociumaka~\cite{KempaKociumaka2023} by
\[
  \deltaspace{T}
  := 
  O\!\left(
    \delta(T)\log\frac{n\log\sigma}{\delta(T)\log n}
  \right)
\]
words.
We call this bound \emph{$\delta$-optimal}~\cite{KempaKociumaka2023}.
The texts $T$ and $\rev(T)$ have the same number of distinct substrings of every length, so indexes for both occupy $O(\deltaspace{T})$ words in total.

\subsection{Text-sorted PLCP samples}\label{sec:movestructures}
To evaluate $D_T(i)$ from \cref{eq:D}, it suffices to have access to
$A(i):=\PLCP[i]$
and
$B(i):=\PLCP[\PhiInv(i)]$
for all $i\in[1..n]$, since $D_T(i)=\max(A(i),B(i))$.
$A$ and $B$ are the LCP lengths with the lexicographic predecessor and successor, respectively.
In what follows, we show that only $O(r)$ samples of $A$ and $B$ are needed to have access to $A$ and $B$.
We store these samples in two lists $\mathcal A$ and $\mathcal B$, respectively, in text order.

For every BWT run, occupying the suffix-array rows $[u..b]$, the relevant \emph{irreducible samples}~\cite{KarkkainenManziniPuglisi2009} are the pairs
$(\SA[u],\LCP[u])$
in
  $\mathcal A$
  and
  $(\SA[b],\LCP[b+1])$
  in
  $\mathcal B$,
where $\LCP[q]=\LCE(\SA[q-1],\SA[q])$ for $q\in[2..n]$ and $\LCP[1]=\LCP[n+1]=0$.
Each list is sorted by text position, that is, by first component.
Position~$1$ starts a sample in both lists, because its BWT letter~$\$$ forms a run of its own.

Having $\mathcal A$ and $\mathcal B$ allows us to compute $A(i)$ and $B(i)$ for any $i\in[1..n]$ in constant time once the last samples starting at or before~$i$ are known, as the following lemma shows; a left-to-right scan of the two lists supplies them.

\begin{lemma}[Piecewise-affine neighboring PLCP values; {\cite[Lemmas~2 and~6]{SanaullahZhiZhang2025}}]\label[lemma]{lem:samples}
The samples in $\mathcal A$ partition $[1..n]$ into $O(r)$ consecutive text intervals.
For an interval starting at $j$ with stored sample $A(j)$, every position $i$ in that interval satisfies
$A(i)=A(j)-(i-j)$
and
$\Phi(i)=\Phi(j)+(i-j)$.
The samples in $\mathcal B$ analogously yield $O(r)$ intervals on which
$B(i)=B(j)-(i-j)$,
where $j$ is the interval's first position.
\end{lemma}

\begin{proof}
The two PLCP recurrences are the reducible-PLCP relations of
\cite[Lemmas~2 and~6]{SanaullahZhiZhang2025}, with breakpoints at the
text positions of BWT-run beginnings and ends, respectively.
The translation formula for $\Phi$ follows from
\cite[Lemma~3(i)]{SanaullahZhiZhang2025}.
\end{proof}

Our enumeration scans only the two text-sorted sample lists~$\mathcal A$ and $\mathcal B$ linearly with a sweep-line.

\section{The MUS Staircase}\label{sec:staircase}

For $i\in[1..n+1]$, let
$R(i)=\min\{j\in[i..n]:T[i..j]\text{ is unique}\}$,
so that $T[i..R(i)]$ is the shortest unique substring starting at $i$.
We use the conventions $\min\emptyset=\infty$ and $\max\emptyset=-\infty$.
Thus $R(n+1)=\infty$, whereas $R(i)\le n$ for every $i\in[1..n]$, because the suffix $T[i..n]$ contains the unique end-marker.
Symmetrically, for $j\in[1..n]$, let
$L(j)=\max\{i\in[1..j]:T[i..j]\text{ is unique}\}$,
so that $T[L(j)..j]$ is the shortest unique substring ending at $j$, and $L(j)=-\infty$ if no unique fragment ends at~$j$.
These are the left-fixed and right-fixed shortest unique substrings of Hu, Pei, and Tao~\cite[Definitions~1--2]{HuPeiTao2014}.

\begin{example}
$R(2)=6$, since $T[2..6]=\str{issis}$ is unique while $\str{issi}$ repeats, and $L(6)=4$, since $T[4..6]=\str{sis}$ is unique while $\str{is}$ repeats.
\end{example}

\begin{lemma}[\cite{IlieSmyth2011,HuPeiTao2014,MienoEtAl2016,MienoInenaga2025}]\label[lemma]{lem:witness}
A fragment is unique if and only if it contains a MUS\@.
Consequently, no MUS contains another, and listing $\MUS(T)=\{[s_1..e_1],\ldots,[s_k..e_k]\}$ by increasing starts $s_1<\cdots<s_k$ also lists them by increasing ends $e_1<\cdots<e_k$.
\end{lemma}

\begin{figure}[t]
  \centering
  \includegraphics{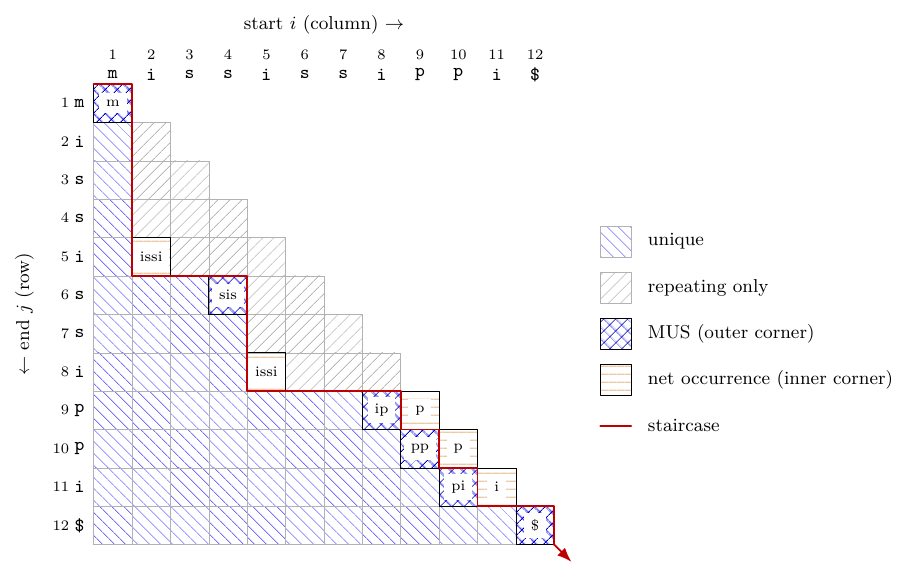}
  \caption{Unique fragments (shaded) of $T=\str{mississippi\$}$ form a staircase (red), whose outer corners are MUSs and inner corners are net occurrences (\cref{sec:net}).}
  \label{fig:staircase}
\end{figure}

\paragraph{The staircase picture.}
In \cref{fig:staircase}, we show the lower diagonal part of a matrix whose cell $(i,j)$ represents $T[i..j]$.
Uniqueness is preserved by extending a fragment, so unique cells form a region bounded by a monotone staircase with outer corners at the MUSs (\cref{lem:corner}).
Its column and row boundaries are $R(i)$ and $L(j)$, respectively.
This staircase shape can be characterized with the following property.

\begin{lemma}[Monotonicity]\label[lemma]{lem:monotone}
For all $i\in[1..n]$ and $j\in[1..n-1]$,
$R(i)\le R(i+1)$ and
$L(j)\le L(j+1)$.
\end{lemma}

\begin{proof}
If $T[i+1..j]$ is unique, then so is its left extension $T[i..j]$.
Thus, every end that is feasible for $R(i+1)$ is feasible for $R(i)$, and the minimum over the larger set is not larger; this includes the case $R(i+1)=\infty$.
The statement for $L$ follows in the same way from right extensions.
\end{proof}

The connection between $L$, $R$, and the MUSs follows from the following known fact.

\begin{lemma}[{\cite[Definition~3]{HuPeiTao2014}}]\label[lemma]{lem:corner}
An interval $[s..e]$ is a MUS if and only if
\( e=R(s)\)
  and
  \( s=L(e)\).
\end{lemma}

Hence, having $L$ and $R$ at hand, we can find, for any given text position $i$, the leftmost MUS covering $i$.

\begin{lemma}[Next MUS]\label[lemma]{lem:next}
Given $i\in[1..n]$, set
$ e:=R(i)$ and $s:=L(e)$.
Then $[s..e]$ is the leftmost MUS whose start is at least $i$.
\end{lemma}

\begin{proof}
By \cref{lem:witness}, the unique fragment $T[i..R(i)]$ contains a MUS.
The minimality of $R(i)$ forces that MUS to end at $e=R(i)$, and its start is $s=L(e)$ by \cref{lem:corner}.
Any earlier MUS starting at or after $i$ would end before $e$, a contradiction.
\end{proof}

Putting all together, this gives the following sweep-line algorithm.

\begin{figure}[t]
  \centering
  \includegraphics{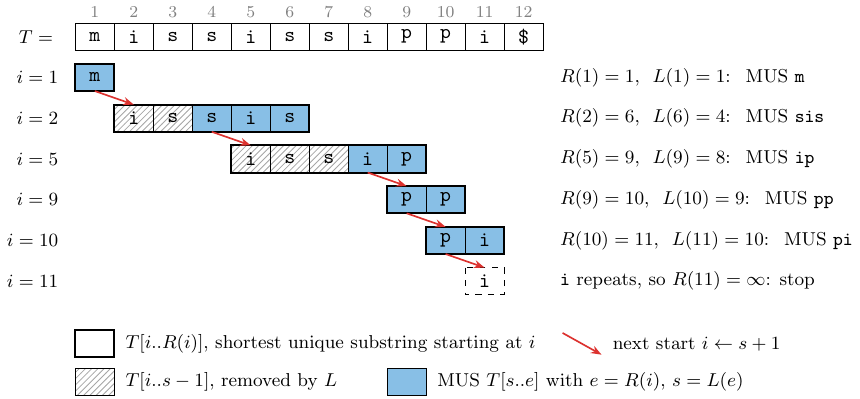}
  \caption{Staircase enumeration on $T=\str{mississippi\$}$: $R(i)$ finds a unique prefix, $L(R(i))$ shortens it to a MUS (blue), and the next iteration starts at $s+1$ (red arrows).}
  \label{fig:musextend}
\end{figure}

\paragraph{Algorithm.}
Our staircase enumerator repeatedly applies \cref{lem:next}:
First, set $i \gets 1$. 
While $R(i)<\infty$, set $e\gets R(i)$ and $s\gets L(e)$, subsequently report $[s..e]$, and finally set $i\gets s+1$.
The next search starts at $s+1$ and not at $e+1$ because MUSs may overlap, as \str{ip}, \str{pp}, and \str{pi} do in the example.
\Cref{fig:musextend} shows the complete run on \str{mississippi\$}.
We summarize the complexities of this algorithm in the following theorem.

\begin{theorem}[Generic staircase enumerator]\label[theorem]{thm:generic}
Given $R(i)$ and $L(j)$ can each be evaluated in $t_R$ time,
we can enumerate 
all $k=|\MUS(T)|$ MUSs
from left to right in
$ O((k+1)t_R) $
time using $O(1)$ working words beyond the index.
\end{theorem}

The statement of \cref{thm:generic} follows by applying \cref{lem:next} once per output, then checking the final endpoint $R(n+1)=\infty$ after the last MUS~$[n..n]$; cf. the classical left-end scan~\cite[Figure~12]{IlieSmyth2011}.

\section{Breakpoint Enumeration in BWT-Run Space}\label{sec:move}

Our algorithm of \cref{thm:generic} merges the two PLCP partitions of \cref{lem:samples}.
It depends on the following expression of $R$ through the neighbor values of \cref{eq:D}.

\begin{lemma}[{\cite[Section~5]{IlieSmyth2011},\cite[Lemma~5]{MienoEtAl2019}}]\label[lemma]{lem:D}
For every $i\in[1..n]$, $D_T(i)$ is the length of the longest prefix of $T[i..n]$ that occurs at least twice in $T$.
Since the suffix $T[i..n]$ is unique, $D_T(i)\le n-i$, and therefore
$ R(i)=i+D_T(i)$.
\end{lemma}

To obtain the merged list of the two PLCP partitions, we define their refinement as follows.
A \emph{refined interval} is a maximal consecutive interval $J=[j..j']$ containing no interior sample start from either list.
Importantly, there are $O(r)$ such intervals.

\begin{lemma}[Constant endpoint on refined intervals]\label[lemma]{lem:plateau}
Let $J=[j..j']$ be a refined interval, and let $j_A$ and $j_B$ be the last sample starts at or before $j$ in $\mathcal A$ and $\mathcal B$, respectively.
Set
\(
  \eta_J := \max(j_A+A(j_A),\;j_B+B(j_B)).
\)
Then every $i\in J$ satisfies $R(i)=\eta_J$.
\end{lemma}

\begin{proof}
By \cref{lem:samples}, for every $i \in J$,
\[
  D_T(i)=\max \left(A(j_A)-(i-j_A),\;B(j_B)-(i-j_B)\right)
        =\eta_J-i.
\]
By \cref{lem:D}, $R(i)=i+D_T(i)=\eta_J$.
\end{proof}

\begin{lemma}[MUSs at endpoint jumps; cf.\ {\cite[Figure~12]{IlieSmyth2011}}]\label[lemma]{lem:jump}
For each $i\in[1..n]$, the interval $[i..R(i)]$ is a MUS if and only if $R(i)<R(i+1)$.
\end{lemma}

\begin{proof}
Since $R(i)\le n$, the fragment $T[i..R(i)]$ is unique, and $T[i..R(i)-1]$ is repeating by the minimality of $R(i)$, so $T[i..R(i)]$ is a MUS if and only if $T[i+1..R(i)]$ is repeating, since every fragment it properly contains lies in one of these two.
By \cref{lem:monotone}, $T[i+1..R(i)]$ is repeating exactly when $R(i+1)>R(i)$.
\end{proof}

\begin{theorem}[BWT-run-space MUS enumeration]\label[theorem]{thm:main}
Let $r$ be the number of BWT runs of $T$ and $k=|\MUS(T)|$.
Given the two \emph{text-sorted} sampled-PLCP lists $\mathcal A$ and $\mathcal B$ of \cref{sec:movestructures}, occupying $O(r)$ words in total, 
we can enumerate
all MUSs of $T$ in increasing start order in
$O(r+k)=O(r)$
time using $O(1)$ additional words.
\end{theorem}

\begin{proof}
Merge the two ordered sample-start lists into the starts of the refined intervals.
Maintain the most recent sample from each list and compute $\eta_J$ in constant time for each refined interval $J=[j..j']$, as in \cref{lem:plateau}.
If the endpoint value on the next interval is strictly larger than $\eta_J$, report $[j'..\eta_J]$.
For the last interval compare against $R(n+1)=\infty$.
By \cref{lem:jump}, every report is a MUS and every MUS is reported: a strict increase can occur only at the final position of a constant-endpoint refined interval.
The intervals are processed in increasing order, so no duplicate is emitted.

The two sample lists have $O(r)$ entries, hence their merge processes $O(r)$ refined intervals.
It uses two list pointers, two current sample values, and the current endpoint values, all $O(1)$ words.
Each refined interval reports at most one MUS, so $k=O(r)$ and the total time is $O(r)$.

\end{proof}

The time bounds of \cref{thm:main} exclude the construction of the sample lists~$\mathcal A$ and $\mathcal B$, which is topic of the next section.

\section{Preprocessing from the Run-Length BWT}\label{sec:preprocessing}

We now construct the two sample lists directly from the RLBWT, improving on the $O(n)$-time, $O(r)$-space PLCP construction of Sanaullah et al.~\cite{SanaullahEtAl2026}.

\begin{theorem}[RLBWT preprocessing]\label[theorem]{thm:rlbwt-preprocess}
Given the run-length encoded BWT of $T$, the lists $\mathcal A$ and $\mathcal B$ can be constructed deterministically in $O(r\log^4 n)$ time using $O(r)$ words.
Consequently, all MUSs of $T$ can be enumerated in increasing order of their starts from the RLBWT alone within the same bounds.
\end{theorem}

The lists consist of suffix-array positions and LCP values at the $O(r)$ BWT-run boundaries.
The permutation $\FL=\LF^{-1}$ visits the suffixes in text order and $\PhiInv$ visits them in sorted order, so both lists could be read off by walking along these permutations, but only in $\Theta(n)$ time.
We shortcut these walks in five steps.
\Cref{sec:fl} shows that $\FL$ permutes only $r$ intervals and that the suffix-array samples are distances along its cycle.
\Cref{sec:rauzy} introduces Rauzy induction, which shortens such a cycle while recording the skipped parts in return words, and \cref{sec:marks} shows that additive weights of these words suffice to recover the distances.
\Cref{sec:samples} applies this to $\FL$ and then to $\PhiInv$, and \cref{sec:accel} makes the induction fast.
Our running example is $T=\str{xyxxyxyx\$}$, a prefix of the Fibonacci word followed by~$\$$, whose BWT $\str{xyyy\$xxxx}$ has $r=4$ runs.

\subsection{The RLBWT as an interval exchange}\label{sec:fl}

A \emph{$d$-piece interval exchange} is a permutation $\pi$ of $[1..n]$ such that $[1..n]$ is cut into $d$ consecutive intervals, the \emph{pieces}, each of which $\pi$ translates, and the images of the pieces again cut $[1..n]$ into consecutive intervals.
Each piece carries a label, and $|\alpha|$ denotes the width of the piece labelled~$\alpha$.
The \emph{top order} lists the labels by the positions of their pieces, and the \emph{bottom order} by the positions of their images.

\begin{figure}[t]
  \centering
  \includegraphics{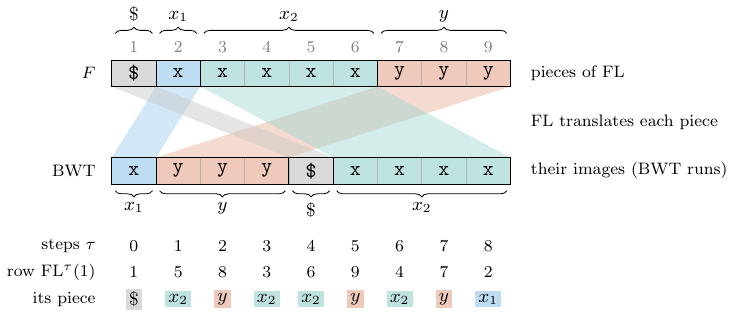}
  \caption{The interval exchange $\FL$ for $T=\str{xyxxyxyx\$}$.
  Top: the rows (visualized horizontally) with their letters in~$F$, cut into the four pieces of~$\FL$.
  Bottom: the images of the pieces, which are the four BWT runs.
  Following $\FL$ from row~$1$ reaches, after $\tau$ steps, the row of the suffix starting at~$\tau$, so $\SA$ of that row is~$\tau$.
  In detail, $\SA[q]= \tau$ for the row $q$ reached after $\tau$ steps with the border case $\SA[1] = n$ for $\tau=0$.
  The letters of the visited pieces spell $\str{\$xyxxyxyx}$, the text rotated by one position.}
  \label{fig:fl}
\end{figure}

Number the BWT rows $1,\ldots,n$.
The map $\LF$ sends the rows of each BWT run, keeping their order, onto consecutive rows of the block of its letter in the first column~$F$, because equal letters keep their relative order.
Prefix sums over the runs give these translations.
Hence $\FL=\LF^{-1}$ is an $r$-piece interval exchange of $[1..n]$ (cf.~\cite{NishimotoTabei2021,BrownLangmead2026}): its pieces are the images of the BWT runs under $\LF$, and their images are the runs themselves (\cref{fig:fl}).

The map $\FL$ sends the row of the suffix starting at~$i$ to the row of the suffix starting at $i+1$, cyclically, and row~$1$ holds the suffix $\$$, which starts at~$n$.
Its cycle from row~$1$ therefore visits the suffixes starting at $n,1,2,\ldots,n-1$, in this order; in particular, $\FL$ consists of a single cycle.
So $\SA[q]$ is the number of steps from row~$1$ to row~$q$ along this cycle, where $0$ steps stand for $\SA[1]=n$.
We need these distances only for $O(r)$ rows, and the remainder of this section obtains them without walking along the cycle.

\subsection{First-return words and Rauzy induction}\label{sec:rauzy}

Let $\pi$ be a single-cycle $d$-piece interval exchange of $[1..n]$.
For $m\in[1..n]$, the \emph{first-return map} $\pi_m$ sends $p\in[1..m]$ to the first of the points $\pi(p),\pi^2(p),\ldots$ that lies in $[1..m]$.
The \emph{return word} of $p$ lists the labels of the pieces of $\pi$ that contain $p,\pi(p),\ldots$, up to but excluding this first return; it records the excursion outside $[1..m]$ that $\pi_m$ skips.
For $m = n$, every return word is a single label.
Rauzy induction~\cite{Rauzy1979} is a method to compute $\pi_{m_2}$ from $\pi_{m_1}$ with $m_2 < m_1$.
While first-return maps exist for arbitrary values of $m_1$ and $m_2$, 
we here need a specialized version, which determines the next step by the right-most pieces.

\begin{figure}[t]
  \centering
  \includegraphics{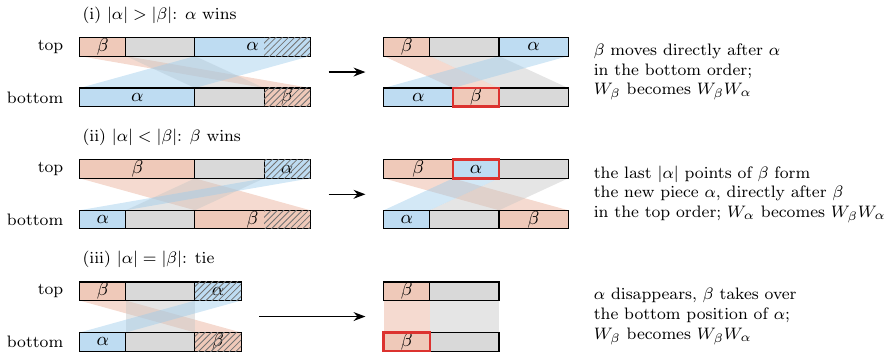}
  \caption{The three cases of a Rauzy step (\cref{lem:rauzy}), with $\alpha$ last in the top order, $\beta$ last in the bottom order, and a further piece (gray).
  Left: before the step; the hatched points, the last $\min(|\alpha|,|\beta|)$ points of $[1..m]$, form the end of the piece~$\alpha$ and the end of the image of~$\beta$, and are removed.
  Right: after the step; the label whose position changed is outlined.
  (i)~The points of $\beta$ were mapped into the removed part; they now continue through the end of~$\alpha$ to the end of the image of~$\alpha$.
  (ii)~The last $|\alpha|$ points of $\beta$ were mapped onto the removed piece~$\alpha$; they continue to the image of~$\alpha$ and form the new piece~$\alpha$.
  (iii)~The piece $\alpha$ is removed, and the points of $\beta$ continue to the image of~$\alpha$.}
  \label{fig:rauzystep}
\end{figure}

We build upon the idea of \cite{DolcePerrin2017} to produce return words with the Rauzy induction that decreases $m$ step by step.
The following lemma shows inductively that each map $\pi_m$ it produces is again an interval exchange in which all points of a piece~$\alpha$ share their return word, denoted~$W_{\alpha}$; \cref{fig:rauzystep} illustrates its three cases.

\begin{lemma}[Rauzy step]\label[lemma]{lem:rauzy}
Let $\alpha$ be the last label in the top order of $\pi_m$ and $\beta$ the last label in its bottom order.
If $\alpha=\beta$, then $m=1$.
Otherwise, $\pi_{m-\min(|\alpha|,|\beta|)}$ arises from $\pi_m$ as follows.
\begin{enumerate}[label=(\roman*)]
\item If $|\alpha|>|\beta|$ (\emph{$\alpha$ wins}), the piece $\alpha$ shrinks by $|\beta|$, label $\beta$ moves directly after $\alpha$ in the bottom order, and $W_{\beta}$ becomes $W_{\beta}W_{\alpha}$.
\item If $|\alpha|<|\beta|$ (\emph{$\beta$ wins}), the piece $\beta$ shrinks by $|\alpha|$, label $\alpha$ moves directly after $\beta$ in the top order, and $W_{\alpha}$ becomes $W_{\beta}W_{\alpha}$.
\item If $|\alpha|=|\beta|$ (a \emph{tie}), label $\alpha$ disappears, label $\beta$ takes over the bottom position of~$\alpha$, and $W_{\beta}$ becomes $W_{\beta}W_{\alpha}$.
\end{enumerate}
\end{lemma}

\begin{proof}
Removing the last $\min(|\alpha|,|\beta|)$ points gives the strict Rauzy transformations and their return-word concatenations~\cite{Rauzy1979,DolcePerrin2017}.
In the discrete tie case, the piece $\alpha$ is removed entirely, and the points
of $\beta$ continue through $\alpha$, giving $W_{\beta}W_{\alpha}$.
If $\alpha=\beta$, the last piece does not change; 
since the first-return map of a single cycle is itself a single cycle, 
this forces $m=1$.
\end{proof}

In all three cases, the new return word is $W_{\beta}W_{\alpha}$: 
the affected points first perform the excursion recorded by $W_{\beta}$ and then pass through the removed part of~$\alpha$, whose excursion is recorded by $W_{\alpha}$.

The following holds in the strict steps, Cases~(i) and~(ii), where we call the label that wins the \emph{winner}~$\gamma$ and the other label the \emph{loser}~$\zeta$:
The winner~$\gamma$ shrinks but keeps its return word~$W_\gamma$, 
whereas the loser keeps its width~$|\zeta|$, and its return word~$W_\zeta$ is extended by~$W_\gamma$, on the right in case~(i) and on the left in case~(ii).
In a tie, $\beta$ keeps its width and gets a longer return word, while $\alpha$ disappears; hence fewer than $d$ ties occur.

Every step decreases $m$, and the induction ends with $m=1$.
Then the first return of the point~$1$ to $[1..1]$ happens only after $\pi$ has visited all $n$ points of its cycle.
Hence, the single remaining return word lists the labels of the pieces that contain $1,\pi(1),\ldots,\pi^{n-1}(1)$: it is the whole cycle, read from~$1$.

\begin{figure}[p]
  \centering
  \includegraphics{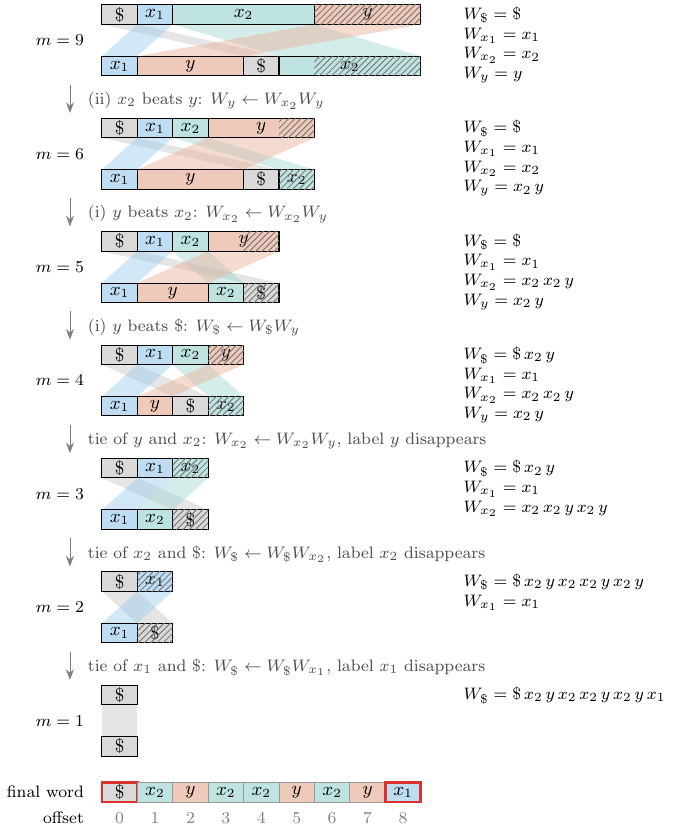}
  \caption{Rauzy induction on the interval exchange $\FL$ of \cref{fig:fl}.
  Each panel shows the pieces of $\pi_m$ (top bar), their images (bottom bar), and the return words.
  The hatched points, the last $\min(|\alpha|,|\beta|)$ points of $[1..m]$, are removed in the next step, which extends a return word (cf.~\cref{lem:rauzy}).
  The two consecutive wins of~$y$ form one phase (\cref{sec:accel}).
  At $m=1$, the remaining word is the whole cycle of $\FL$ from row~$1$.
  The singleton labels $\$$ and $x_1$ occur at offsets $0$ and~$8$, which are the suffix-array values of rows $1$ and~$2$ (with $0$ standing for $\SA[1]=n=9$).}
  \label{fig:rauzy}
\end{figure}

For $\FL$ in our example, 
the final word is $\$\,x_2\,y\,x_2\,x_2\,y\,x_2\,y\,x_1$, 
and its letters spell $\str{\$xyxxyxyx}$ (\cref{fig:rauzy}): Rauzy induction reassembles the text, rotated by one position, from its RLBWT.
Here $x_1$ and $x_2$ denote the first and the second $F$-interval containing letter~$\mathtt{x}$ 
($y$ has no subscript because there is only one $\mathtt{y}$ interval).

Plain Rauzy induction may take $\Theta(n)$ steps, for example when a wide piece repeatedly beats narrow ones (cf.~later \cref{fig:phase} ); \cref{sec:accel} groups such steps.

\subsection{Extracting marked offsets}\label{sec:marks}

Let $\pi$ be a single-cycle $d$-piece interval exchange of $[1..n]$,
and let $X\subseteq[1..n]$ be a set of marked points containing an origin~$p_0$.
For $p\in X$, the \emph{cycle distance} $\tau(p)$ from $p_0$ to $p$
is the unique integer $k\in[0..n-1]$ such that $\pi^k(p_0)=p$.
For instance, if $\pi=\FL$ and $p_0=1$, then $\tau(p)=\SA[p]\bmod n$ (cf.~\cref{sec:fl}).
Our goal is to compute these distances without explicitly constructing the final return word of the Rauzy induction.

Moreover, we need the cycle distances of only a few marked points.
Let $X\subseteq[1..n]$ be a set of marked points containing an origin~$p_0$.
First cut the pieces directly before and after every marked point.
This keeps $\pi$ an interval exchange, now with at most $d+2|X|$ pieces, in which every marked point forms a piece of width~$1$ with a label of its own, a \emph{marked label}.
In the final word, every label occurs once for each point of its piece, so a marked label occurs exactly once, at the offset equal to the number of steps from~$1$ to its point.
In \cref{fig:rauzy}, the singleton labels $\$$ and $x_1$ behave like marked labels.
The induction never needs the words themselves, because of the following invariant.

\begin{lemma}[Mark-free winners]\label[lemma]{lem:markfree}
At every stage of Rauzy induction, every marked label occurs in exactly one current return word, which belongs to a piece of width~$1$.
In particular, the winner of a strict step has no marked label in its return word.
\end{lemma}

\begin{proof}
At every stage of Rauzy induction, 
the excursions starting at the points of $[1..m]$ partition the original cycle of $\pi$:
each point of $[1..n]$ belongs to the excursion starting at the last point of $[1..m]$ encountered at or before it along the cycle.

All points of a piece of width $w$ share their return word, so every label in this word is visited at least $w$ times.
A marked point is visited only once, so its label lies in a single return word, of a piece of width~$1$.
The winner of a strict step has width at least~$2$.
\end{proof}

Strict steps copy only the winner's word, so marked labels are never copied.
The offset of a marked label within its current word changes in only two ways: when a word is prepended to the word that contains it, the offset grows by the length of the prepended word, and at a tie that forms $W_{\beta}W_{\alpha}$, the marked labels of $W_{\alpha}$ shift by the length of $W_{\beta}$.
So it suffices to maintain the lengths of the current words and these shifts.

For $\PhiInv$, we will moreover count the points of a set $Y\subseteq[1..n]$ along the cycle, where $Y$ is a union of $O(d)$ intervals; after cutting the pieces at the boundaries of $Y$, every label lies inside or outside~$Y$.
We therefore assign to a word $W_\alpha$ its \emph{weight}~$\mu_\alpha$, the pair consisting of its length $|W_\alpha|$ and the number of its labels inside~$Y$.
Weights add under concatenation, and so do the shifts of marked labels.

Suppose that we have cut the pieces.
For every label~$\alpha$, we maintain the following:
\begin{itemize}
	\item the weight $\mu_{\alpha}$ of $W_{\alpha}$,
	\item the weight $\mathit{pre}_{\alpha}$ prepended to $W_{\alpha}$ since the tie that last formed it, and
	\item a binary tree $\mathcal{T}(\alpha)$ whose leaves are the marked labels in $W_{\alpha}$ and whose edges carry weight offsets.
\end{itemize}
The offset of a marked label in $W_{\alpha}$ is $\mathit{pre}_{\alpha}$ plus the sum of the edge offsets on its path from the root.
Initially, $\mu_{\alpha}$ is the weight of the single label~$\alpha$, $\mathit{pre}_{\alpha}=0$, and the tree $\mathcal{T}(\alpha)$ is a single leaf if $\alpha$ is marked and empty otherwise.
The tree helps us to compute the distances from a given origin $p_0$ to positions in~$X$ and the number of points of $Y$ along the way space-efficiently:

In a strict step (cf.~\cref{lem:rauzy}), the loser's word receives the winner's word, appended in case~(i) and prepended in case~(ii).
So we add the winner's weight to the loser's weight, and in case~(ii) also to its value~$\mathit{pre}$; by \cref{lem:markfree}, no tree changes.
At a tie, where $W_{\beta}$ becomes $W_{\beta}W_{\alpha}$, we create a new root whose children are the roots of $\beta$ and~$\alpha$, 
with edge offsets $\mathit{pre}_{\beta}$ and $\mu_{\beta}+\mathit{pre}_{\alpha}$, 
set it to $\mathcal{T}(\beta)$, 
and then set $\mu_{\beta}$ to $\mu_{\beta}+\mu_{\alpha}$ and $\mathit{pre}_{\beta}$ to zero.
The trees $\mathcal{T}(\cdot)$ have at most $|X|$ leaves, and every tie adds one inner node.

\begin{figure}[tp]
  \centering
  \includegraphics{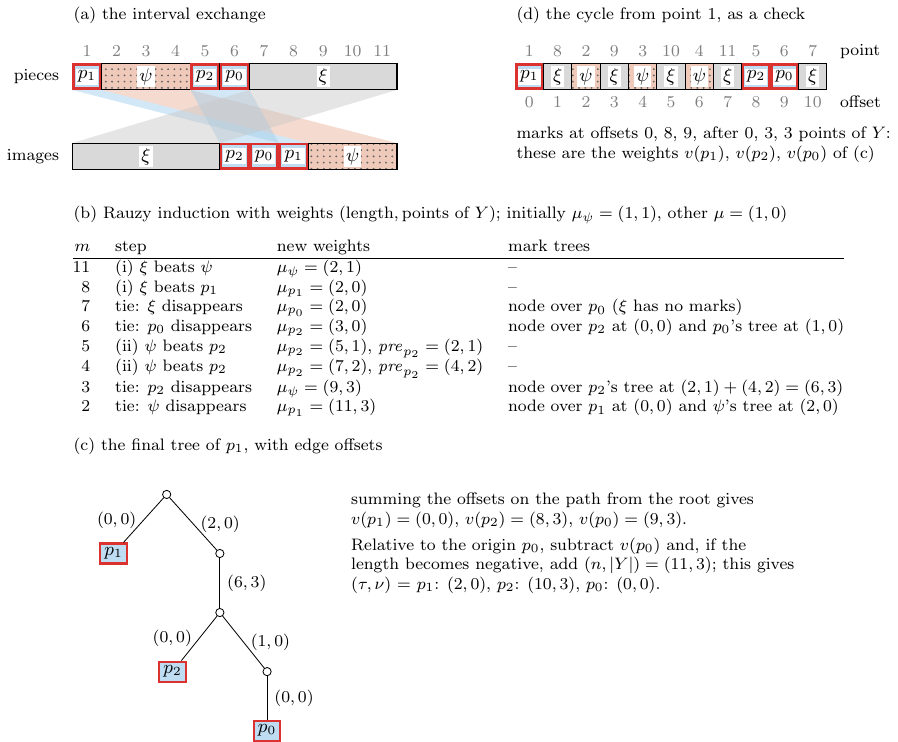}
  \caption{\Cref{lem:orbit} on a single-cycle interval exchange of $[1..11]$ with the marked points $p_1=1$, $p_2=5$, and the origin $p_0=6$, whose pieces are labeled by the points themselves, and with $Y$ the piece~$\psi$ (dotted).
  (a)~The pieces and their images.
  (b)~Rauzy induction storing only weights, pairs of a length and a number of points of~$Y$.
  A strict step adds the winner's weight to the loser's, and also to the loser's value $\mathit{pre}$ if the winner's word is prepended, as in the two wins of~$\psi$ over~$p_2$.
  A tie adds a node to the mark trees, with the edge offsets of \cref{lem:orbit}.
  (c)~The final tree; summing the offsets gives the weights $v(p)$, and subtracting $v(p_0)$, with $(n,|Y|)$ added on wrap-around, gives $(\tau(p),\nu(p))$.
  (d)~The cycle from point~$1$ confirms the weights: $p_1$, $p_2$, and $p_0$ occur at offsets $0$, $8$, and~$9$, after $0$, $3$, and $3$ points of~$Y$.}
  See \cref{fig:orbitsteps} for a visualization of all Rauzy steps.
  \label{fig:orbit}
\end{figure}

\begin{figure}[tp]
  \centering
  \includegraphics{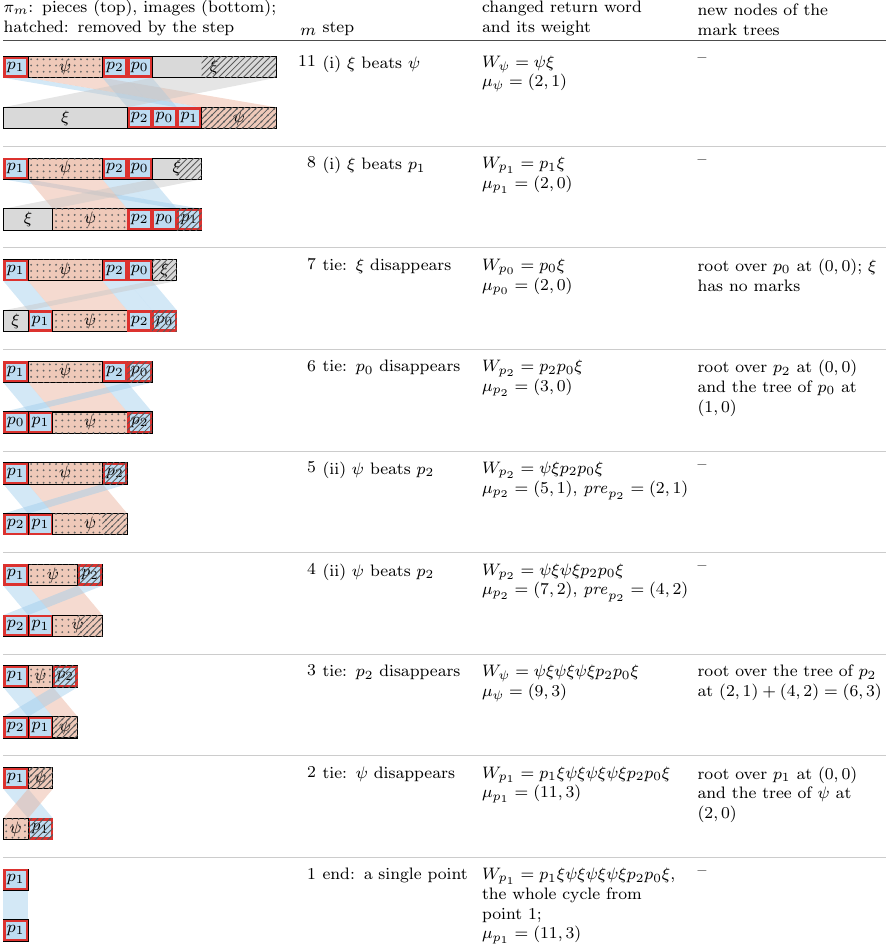}
  \caption{Every step of the induction of \cref{fig:orbit}, one row per value of~$m$.
  Left: the pieces of $\pi_m$ and their images; the marked points are outlined, the piece~$\psi$ forming $Y$ is dotted, and the hatched points are removed by the step of this row.
  Right: the corresponding row of \cref{fig:orbit}(b), extended by the changed return word, whose length and number of occurrences of~$\psi$ form its weight.
  The words are shown only for checking; the algorithm stores just the weights, the values $\mathit{pre}$, and the mark trees, and the final tree is \cref{fig:orbit}(c).}
  \label{fig:orbitsteps}
\end{figure}

At the end of the Rauzy induction, 
the last return word represents the entire cycle starting at point~$1$.
For $p\in X$, let $\overline{\tau}(p) \in [0..n-1]$ be the unique integer satisfying $\pi^{\overline{\tau}(p)}(1) = p$.
(We write $\overline{\tau}$ instead of $\tau$ to distinguish the cycle distance from~$1$ from the cycle distance from~$p_0$.)
We define the weight of the prefix preceding the marked label of~$p$ as
$v(p) := (\overline{\tau}(p), \overline{\nu}(p))$
with $\overline{\nu}(p) := |Y \cap \{\pi^i(1) : i \in [0..\overline{\tau}(p)-1] \}|$.
The first component $\overline{\tau}(p)$ counts the steps from~$1$ to~$p$,
and the second component $\overline{\nu}(p)$ counts the points of~$Y$ encountered before reaching~$p$.
If $\gamma$ is the last remaining label, 
then $v(p)$ equals $\mathit{pre}_{\gamma}$ plus the sum of the edge offsets on the path from the root to the leaf of~$p$.
Thus, one traversal of $\mathcal{T}(\gamma)$, accumulating the weight offsets along the paths, yields all values $v(p)$ for $p\in X$.
The weights $v(p)$ are measured from point~$1$ instead of from the origin~$p_0$ ---
we obtain the desired cycle distances $\tau(p)$ and counts $\nu(p)$ by shifting the origin:
\[
(\tau(p), \nu(p)) =
\begin{cases}
	v(p) - v(p_0)
		& \text{if } \overline{\tau}(p) \geq \overline{\tau}(p_0),\\
	v(p) - v(p_0) + (n, |Y|)
		& \text{otherwise.}
\end{cases}
\]
\Cref{fig:orbit} shows this bookkeeping on a small example, and \cref{fig:orbitsteps} shows each of its steps.
We summarize these steps with the following lemma.

\begin{lemma}[Marked orbits]\label[lemma]{lem:orbit}
Let $\pi$ be a single-cycle $d$-piece interval exchange of $[1..n]$, let $X\subseteq[1..n]$ be a set of marked points containing an origin~$p_0$, and let $Y\subseteq[1..n]$ be a union of $O(d)$ intervals.
For $p\in X$, let $\tau(p)$ be the number of steps from $p_0$ to $p$ along the cycle, and let $\nu(p)$ be the number of points of $Y$ among $p_0,\pi(p_0),\ldots,\pi^{\tau(p)-1}(p_0)$.
We can compute all values $\tau(p)$ and $\nu(p)$ in $O(d+|X|)$ words with Rauzy inductions storing only weights and offsets of marked labels.
\end{lemma}

Plain Rauzy induction can take $\Theta(n)$ steps; \cref{lem:accel} in \cref{sec:accel} shows how to perform this computation in $O((d+|X|)\log^2n)$ time.

\subsection{Constructing the SA and LCP samples}\label{sec:samples}

We call one application of \cref{lem:orbit} to an interval exchange with $O(r)$ pieces and $O(r)$ marked points a \emph{marked-orbit computation}.
We first apply it to $\FL$ and then, repeatedly, to $\PhiInv$.

\begin{lemma}[Suffix-array values at run boundaries]\label[lemma]{lem:sa}
One marked-orbit computation on $\FL$ yields the values $\SA[u]$ and $\SA[b]$ for every BWT run~$[u..b]$, and the values of $\SA$ at the first row of each letter block of~$F$.
\end{lemma}
\begin{proof}
By \cref{sec:fl}, $\SA[q]$ is the number of steps from row~$1$ to row~$q$ along the cycle of $\FL$, where $0$ stands for~$n$.
Apply \cref{lem:orbit} to $\FL$ with origin row~$1$, with $Y=\emptyset$, and with the $O(r)$ requested rows as marked points.
\end{proof}

For the LCP values, cut $[1..n]$ directly before the position $\SA[u]$ of every run~$[u..b]$; the position $n=\SA[1]$ forms an interval of its own.
By \cref{lem:samples}, $\PLCP[i]=\eta_I-i$ on every interval $I$ of the cut, for a constant $\eta_I$ that is not yet known.
On the same intervals, $\Phi$ is a translation~\cite[Lemma~3(i)]{SanaullahZhiZhang2025}.
At the start $i=\SA[u]$ of an interval, $\Phi(i)=\SA[u-1]$ (read cyclically for $u=1$) is known from \cref{lem:sa}.
Hence, $\PhiInv$ is an interval exchange whose $O(r)$ pieces are the images of the intervals.
Its cycle from $\SA[1]=n$ visits $\SA[1],\SA[2],\ldots,\SA[n]$, i.e., the suffixes in lexicographically sorted order.

For $\ell\ge1$, the \emph{class number} $K_{\ell}(i)$ of a position $i$ is the number of BWT rows $q$ with $q \le\ISA[i]$ and $\LCP[q]<\ell$.
In lexicographic order, the suffixes with a common length-$\ell$ prefix are consecutive and separated from the others by LCP values smaller than~$\ell$~\cite{ManberMyers1993}.
Hence, two suffixes with at least $\ell$ letters each have the same length-$\ell$ prefix if and only if they have the same class number.
For an interval $I$ of the cut, let $\mathit{cut}_I(\ell)$ be the last position $i\in I$ with $\PLCP[i]\ge \ell$, or the position before $I$ if there is none.
Since $\PLCP$ decreases along~$I$, the positions $i\in I$ with $\PLCP[i]\ge \ell$ are exactly those up to $\mathit{cut}_I(\ell)$.

\begin{figure}[t]
  \centering
  \includegraphics{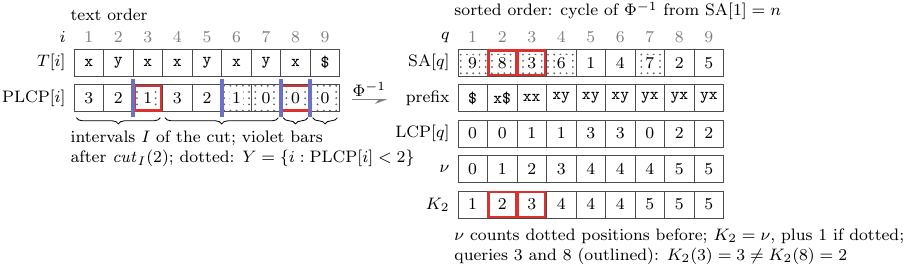}
  \caption{\Cref{lem:classbatch} on the running example $T=\str{xyxxyxyx\$}$ with $\ell=2$.
  Left: in text order, $\PLCP$ decreases by one along every interval~$I$ of the cut, so $Y=\{i : \PLCP[i]<2\}$ is the part of each interval after its cutoff $\mathit{cut}_I(2)$ (violet bar).
  Right: the cycle of $\PhiInv$ from $\SA[1]=n$ visits the suffixes in lexicographic order, and a position lies in~$Y$ exactly if its row starts a new class of length-$2$ prefixes.
  Hence, $\nu(i)$, the number of positions of~$Y$ before~$i$ on the cycle, yields the class number $K_2(i)$.
  The outlined queries $3$ and~$8$ arise in \cref{lem:double} when testing $\PLCP[1]\ge4$ with $\Phi(1)=6$: their class numbers differ, so $\PLCP[1]<4$; indeed, $\PLCP[1]=3$.}
  \label{fig:classbatch}
\end{figure}

\begin{lemma}[Batched class numbers]\label[lemma]{lem:classbatch}
If $\mathit{cut}_I(\ell)$ is known for every interval~$I$, then one marked-orbit computation on $\PhiInv$ yields the class numbers $K_{\ell}(i)$ of any $O(r)$ positions~$i$.
\end{lemma}
\begin{proof}
Apply \cref{lem:orbit} to $\PhiInv$ with origin $\SA[1]=n$, with the given positions as marked points, and with $Y=\{i:\PLCP[i]<\ell\}$, which by assumption is a known union of $O(r)$ intervals.
As the cycle visits the suffixes in lexicographic order, $\nu(i)$ counts the BWT rows $q$ with $q<\ISA[i]$ with $\LCP[q]<\ell$, so $K_{\ell}(i)=\nu(i)+1$ if $\PLCP[i]<\ell$ and $K_{\ell}(i)=\nu(i)$ otherwise.
\Cref{fig:classbatch} shows this for the running example with $\ell=2$.
\end{proof}

\begin{lemma}[Cutoffs at all dyadic lengths]\label[lemma]{lem:double}
The cutoffs $\mathit{cut}_I(\ell)$ for all intervals $I$ and all powers of two $\ell\le n$ can be computed with $O(\log^2n)$ marked-orbit computations and $O(r\log^3n)$ further time, and stored in $O(r)$ words.
\end{lemma}

\begin{proof}
For $\ell=1$, note that $\PLCP[i]=0$ holds exactly if $\ISA[i]$ is the first row of a letter block of~$F$, and \cref{lem:sa} gives these positions.
As $\PLCP$ decreases along an interval and is nonnegative, such a position can only be the last one of its interval, which determines $\mathit{cut}_I(1)$.

From $\ell$ to $2\ell$: let $i\in I$ with $i\le\mathit{cut}_I(\ell)$, so that $\PLCP[i]\ge \ell$, and let $j=\Phi(i)$.
Since $T[i..]$ and $T[j..]$ already share their first $\ell$ letters, $\PLCP[i]\ge2\ell$ holds if and only if both suffixes have at least $2\ell$ letters and $K_{\ell}(i+\ell)=K_{\ell}(j+\ell)$.
The positions of $I$ with this property form a prefix of~$I$, so a binary search on each interval finds $\mathit{cut}_I(2\ell)$.
We search all intervals in parallel: each of the $O(\log n)$ rounds asks for two class numbers per interval, which one marked-orbit computation answers by \cref{lem:classbatch}; locating the probes and their values $\Phi(i)$ takes $O(r\log r)$ time per round.
Over the $O(\log n)$ doublings, this gives $O(\log^2n)$ marked-orbit computations.

For the storage, consider an interval $I=[i_1..i_2]$.
There, $\mathit{cut}_I(\ell)=\min(i_2,\max(i_1-1,\eta_I-\ell))$.
If some computed cutoff lies in $[i_1..i_2-1]$, it reveals~$\eta_I$; otherwise, every cutoff is $i_1-1$ or~$i_2$, and the largest $\ell$ with $\mathit{cut}_I(\ell)=i_2$ determines them all.
Hence one number per interval suffices.
\end{proof}

It remains to compute the LCP values of the samples.
Each of them is either zero (at row~$1$ and after the last run) or $\LCP[u]=\LCE(i,j)$ for a run~$[u..b]$ with $u>1$, where $i=\SA[u]$ and $j=\SA[u-1]$ are known from \cref{lem:sa}.
We compute all these values together by doubling.
For every such run, start with $\lambda=0$; for $\ell=2^{\lfloor\log n\rfloor},\ldots,2,1$ in this order, increase $\lambda$ by $\ell$ if both suffixes $T[i+\lambda..]$ and $T[j+\lambda..]$ have at least $\ell$ letters and $K_{\ell}(i+\lambda)=K_{\ell}(j+\lambda)$; at the end, $\lambda=\LCE(i,j)$.
For each $\ell$, we recover the cutoffs from the stored numbers in $O(r)$ time and obtain all class numbers by one marked-orbit computation (\cref{lem:classbatch}).
Sorting the samples by text position, as in \cref{sec:movestructures}, yields $\mathcal A$ and $\mathcal B$.
Altogether, the lists are obtained with $O(\log^2n)$ marked-orbit computations and $O(r\log^3n)$ further time, using $O(r)$ words.

\begin{remark}
While not required for our purposes, the claims of the above results can be strengthened for independent interest.
First, the proof for \cref{lem:sa} does not restrict the selection of the marked points to the run boundaries; it works for any set of $O(r)$ rows.
Second, the techniques of \cref{lem:classbatch} do not require the positions to be lexicographically neighboring --- the lemma can be stated for computing the LCE of $O(r)$ arbitrary text position pairs.
\end{remark}

\subsection{Accelerating Rauzy induction}\label{sec:accel}
\begin{figure}[t]
  \centering
  \includegraphics{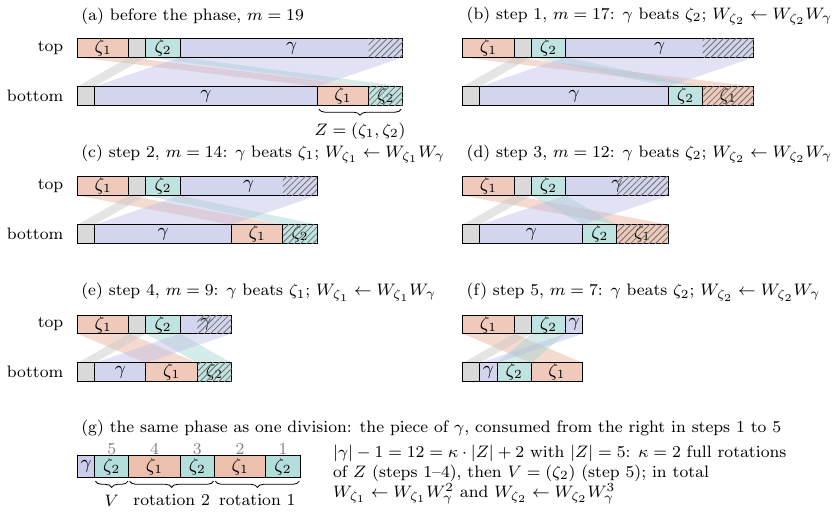}
  \caption{One phase in a single-cycle interval exchange of $[1..19]$.
  (a)~The label~$\gamma$ is last in the top order, so its losers are the labels $Z=(\zeta_1,\zeta_2)$ that follow it in the bottom order.
  (b)--(f)~The five strict steps of the phase.
  Each step removes the hatched points of the previous panel, namely the image of the current last loser together with an equally wide end of the piece of~$\gamma$, 
  and appends $W_\gamma$ to the loser's return word, while the loser keeps its width; the loser moves directly behind~$\gamma$, so $Z$ rotates.
  After step~$5$, $\gamma$ has width~$1$, and the next step, a win of~$\zeta_1$ over~$\gamma$, ends the phase.
  (g)~The phase performs these steps at once: $|\gamma|-1=12=2\cdot5+2$ gives $\kappa=2$ full rotations of~$Z$ and $V=(\zeta_2)$, the longest suffix of~$Z$ of width at most~$2$.}
  \label{fig:phase}
\end{figure}

Our main idea is to group Rauzy steps into phases such that we can evaluate the Rauzy steps of each phase in batch instead of evaluating each step individually.
A \emph{phase} is a maximal sequence of consecutive strict steps with the same winner~$\gamma$.
If $\gamma$ is last in the top order, the losers are the labels following $\gamma$ in the bottom order, consumed from the end; each loser moves directly behind~$\gamma$, so these labels rotate while $\gamma$ shrinks; \cref{fig:phase} shows such a phase in a concrete interval exchange.
The case that $\gamma$ is last in the bottom order is symmetric.
For a sequence $Z$ of labels, $|Z|$ denotes its total width.
We make the following observation for computing the result of one phase.

\begin{lemma}[A phase is a division]\label[lemma]{lem:phase}
Let $\gamma$ have width $|\gamma|$ at the start of a phase, let $Z$ be the sequence of labels following $\gamma$ in the order opposite to its winning side, and let $\kappa=\lfloor(|\gamma|-1)/|Z|\rfloor$.
The phase rotates $Z$ completely $\kappa$ times and then moves the longest suffix $V$ of $Z$ with $|V|\le|\gamma|-1-\kappa|Z|$ to the front of~$Z$.
Afterwards, $\gamma$ has width $|\gamma|-\kappa|Z|-|V|$, every label of $Z$ has received $\kappa$ copies of $W_{\gamma}$, and every label of $V$ one more copy.
The copies are appended if $\gamma$ is last in the top order, and prepended otherwise.
\end{lemma}

\begin{proof}
A strict step requires the winner to keep at least one point, so the phase consumes losers as long as their total width stays at most $|\gamma|-1$.
One full rotation consumes the width $|Z|$ and restores the order of~$Z$, which gives the $\kappa$ rotations.
The remaining losers form the longest suffix $V$ that still fits, and they move to the front one by one.
The return words follow from \cref{lem:rauzy}, as the winner's word does not change during the phase.
\end{proof}

In \cref{fig:rauzy}, the two wins of~$y$ form a phase with winner $\gamma=y$ of width $|\gamma|=3$ and $Z=(\$,x_2)$, so $\kappa=1$ and $V$ is empty.

So a phase is a division with remainder, and, as for the Euclidean algorithm computing the greatest common divisor, the number of phases is logarithmic.

\begin{lemma}[Number of phases]\label[lemma]{lem:phases}
Rauzy induction on a $d$-piece interval exchange of $[1..n]$ consists of $O(d\log n)$ phases and fewer than $d$ ties.
\end{lemma}

\begin{proof}
The fewer than $d$ ties separate the phases into at most $d$ blocks.
Consider a block with phases $1,\ldots,z$, and let $w_t$ and $w'_t$ be the widths of the winner of phase $t$ before and after it.
Consecutive phases have different winners, and the winner of phase $t-1$, now of width $w'_{t-1}$, is the first loser of phase~$t$.
Hence, $w_t\ge w'_t+w'_{t-1}\ge 2\sqrt{w'_tw'_{t-1}}$, that is, with logarithms to base~$2$,
\[
  \log_2\frac{w_t}{w'_t}\ \ge\ 1+\frac12\log_2\frac{w'_{t-1}}{w'_t} \text{~for every~} t \in [2..z].
\]

Summing over $t$ telescopes the last term; since $w'_1\ge1$ and $w'_z\le n$, we obtain
\[
  z\ \le\ 1+\sum_{t=1}^{z}\log_2\frac{w_t}{w'_t}+\frac12\log_2 n.
\]
Widths never increase, and phase $t$ divides the width of its winner by $w_t/w'_t$, so the sum of $\log(w_t/w'_t)$ over all phases is at most $d\log n$.
Summing the bound over the at most $d$ blocks gives $O(d\log n)$ phases.
\end{proof}

By iterating over the phases, we obtain the following complexities.

\begin{lemma}[Accelerated marked orbits]\label[lemma]{lem:accel}
The computation of \cref{lem:orbit} takes $O((d+|X|)\log^2n)$ time using $O(d+|X|)$ words.
\end{lemma}

\begin{proof}
After cutting, the interval exchange has $O(d+|X|)$ pieces.
We keep the top and the bottom order in two balanced binary trees, such as splay trees~\cite{SleatorTarjan1985}, which store the widths with subtree sums and support adding a weight lazily to all labels of a consecutive range.
The losers of a phase form a consecutive range in one of the two trees, so the weight $\mu_{\alpha}$ is the sum of the values accumulated at the two nodes of~$\alpha$, and the top tree also accumulates the values~$\mathit{pre}_{\alpha}$.
By \cref{lem:phase}, a phase consists of $O(1)$ tree operations: read $\mu_{\gamma}$, add $\kappa\,\mu_{\gamma}$ to all labels of~$Z$ and $\mu_{\gamma}$ once more to those of~$V$, which is found by a search on width sums, add the same amounts to the values~$\mathit{pre}$ if the copies are prepended, move $V$ to the front, and shrink~$\gamma$.
By \cref{lem:markfree}, no tree of marked labels changes during a phase, and a tie is handled as in the proof of \cref{lem:orbit}.
Each tree operation takes $O(\log n)$ amortized time, so, by \cref{lem:phases}, the induction takes $O((d+|X|)\log^2n)$ time and $O(d+|X|)$ words.
\end{proof}

\begin{proof}[Proof of \cref{thm:rlbwt-preprocess}]
By \cref{sec:samples}, the lists $\mathcal A$ and $\mathcal B$ are obtained with $O(\log^2n)$ marked-orbit computations and $O(r\log^3n)$ further time, using $O(r)$ words.
By \cref{lem:accel}, each marked-orbit computation takes $O(r\log^2n)$ time and $O(r)$ words, so the total time is $O(r\log^4n)$.
Finally, \cref{thm:main} enumerates the MUSs from $\mathcal A$ and $\mathcal B$ in $O(r)$ further time and $O(1)$ further words.
\end{proof}

\section{Complementary Compressed-Space Tradeoffs}\label{sec:tradeoffs}

The generic staircase of \cref{thm:generic} can also be used with a grammar or a $\delta$-optimal index.
This gives the following complementary space guarantees.

\subsection{Grammar space via internal-fragment uniqueness}

Let us assume that there exists a data structure, called an \emph{internal-fragment uniqueness oracle}, that answers
\[
  \Unique(i,j) := [T[i..j]\text{ occurs exactly once in }T]
\]
for any fragment $T[i..j]$, given by its endpoints, in $t_U$ time using $s_U$ additional words.
Then we obtain the following result.

\begin{lemma}[Grammar endpoint queries]\label[lemma]{lem:g-endpoints}
The maps $R(i)$ and $L(j)$ can each be evaluated in $O(t_U\log n)$ time using $O(1)$ additional working words.
\end{lemma}

The uniqueness threshold is monotone in either endpoint: 
after testing whether the whole suffix or prefix is unique (otherwise the value is $\infty$ or $-\infty$), 
a binary search finds it in $O(\log n)$ oracle calls by \cref{lem:corner}.
With \cref{thm:generic}, we conclude as follows.

\begin{corollary}[Staircase with a uniqueness oracle]\label[corollary]{cor:g-enum}
Given an internal-fragment uniqueness oracle with query time $t_U$ and space $s_U$, all MUSs can be enumerated in
\(
  O((k+1)t_U\log n)
\)
time and $O(s_U)$ space.
\end{corollary}

In what follows, we instantiate a uniqueness oracle with a grammar.
A \emph{straight-line grammar} for $T$ is a context-free grammar with exactly one rule per nonterminal and no cyclic dependencies, so that it generates exactly one string, namely $T$.
Examples are a straight-line program (SLP), with rules of the forms $N\to N_1N_2$ for nonterminals $N,N_1,N_2$ and $N\to c$ for a letter~$c$, and a run-length SLP (RLSLP), which additionally allows rules $N\to N_1^{\rho}$ for $\rho$ copies of~$N_1$.
Its size is the number of rules.

A particular type of grammar is recompression  (see~\cite{DuysterKociumaka2026} for the precise definition).
Recompression generates $T$ by an RLSLP of size $g_{\rm rl}$ and height $h=O(\log n)$.
An \emph{internal pattern matching} (IPM) query receives two fragments $P$ and $Q$ of $T$ with $|Q|<2|P|$ and reports all occurrences of $P$ in $Q$.
Because $Q$ is shorter than $2|P|$, these occurrences form a single arithmetic progression of starting positions, which is reported in constant space.
Duyster and Kociumaka support IPM queries on such a grammar in $O(h)$ time~\cite{DuysterKociumaka2026}.

\begin{lemma}[Global uniqueness from IPM]\label[lemma]{lem:unique-ipm}
Let $P$ be a nonempty fragment of~$T$.
We can decide whether $P$ is unique
in
$O\!\left(h\left\lceil\frac{n}{|P|}\right\rceil\right)$
time using $O(h)$ temporary words asides the grammar.
\end{lemma}

\begin{proof}
Partition $T$ into $\lceil n/|P|\rceil$ consecutive blocks of at most $|P|$ letters and extend each block by the next $|P|-1$ letters, clipped at the end of $T$.
Every occurrence of $P$ starts in one of the original blocks and is fully contained in its extended block.
Each extended block has length at most $2|P|-1<2|P|$, so one IPM query suffices per block.
Stop once two distinct occurrences are found.
\end{proof}

\begin{corollary}[Length-sensitive endpoint queries]\label[corollary]{lem:ipm-endpoints}
Suppose that the shortest unique substring starting at $i$ has length $\ell$.
Then we can evaluate $R(i)$ in
$O\!\left(h\log n\left\lceil\frac{n}{\ell}\right\rceil\right)$
time.
The symmetric bound holds for $L(j)$, with $\ell$ the length of the shortest unique substring ending at $j$.
\end{corollary}

\begin{proof}
  Binary search as in \cref{lem:g-endpoints} tests $O(\log n)$ lengths.
  Each is at least $\ell/2$, because the upper end of the search range is always a unique length and hence at least~$\ell$. 
  We obtain the claim by \cref{lem:unique-ipm}.
\end{proof}

In an iteration reporting a MUS $M=[s..e]$ from position $i\le s$, 
the endpoint queries concern unique substrings of lengths $e-i+1\ge |M|$ and $|M|$, respectively.
Hence, \cref{thm:generic,lem:ipm-endpoints} give the following output-length-sensitive consequence.

\begin{corollary}[Recompression grammar-space enumeration]\label[corollary]{thm:rlslp-enum}
Given an $h$-round recompression RLSLP of size $g_{\rm rl}$ for $T$, 
we can enumerate all MUSs in
$O\!\left(
    h\log n
    \sum_{M\in\MUS(T)}
    \left\lceil\frac{n}{|M|}\right\rceil
  \right)
$
time with $O(g_{\rm rl}+h)$ working space. 
\end{corollary}
For height-balanced grammars with $h=O(\log n)$, the factor $h\log n$ becomes $\log^2n$ in \cref{thm:rlslp-enum}

\subsection{\texorpdfstring{$\delta$}{delta}-optimal space via suffix neighbors}

Without PLCP values, we evaluate \cref{eq:D} by comparing the suffix $T[i..]$ directly with its two lexicographic neighbors.
For $i\in[1..n]$, let $q=\ISA[i]$; the predecessor of $T[i..]$ starts at $\SA[q-1]$ unless $q=1$, and its successor starts at $\SA[q+1]$ unless $q=n$.
Hence, $D_T(i)$ is the larger of these two LCE values, where a missing neighbor contributes~$0$, so by \cref{lem:D}, $R(i)$ needs one ISA query, at most two SA queries, and at most two LCE queries.
For $L$, note that $L(n)=n$, and for $j\in[1..n-1]$ the suffix of $\rev(T)$ starting at $n-j$ is $T[1..j]$ reversed, followed by~$\$$.
With $D_{\rev T}$ defined like $D_T$ on $\rev(T)$, the argument of \cref{lem:D} gives $L(j)=j-D_{\rev T}(n-j)$ if $D_{\rev T}(n-j)<j$, and $L(j)=-\infty$ otherwise.

\begin{corollary}[$\delta$-optimal-space enumeration]\label[corollary]{cor:delta}
Fix any constant $\varepsilon>0$.
Given the $\delta$-optimal SA/ISA and LCE indexes of Kempa and Kociumaka~\cite{KempaKociumaka2023} for $T$ and $\rev(T)$, 
we can enumerate all MUSs from left to right in
\( O((k+1)\log^{4+\varepsilon}n) \)
worst-case time using $O(1)$ working words beyond the indexes.
The indexes occupy $O(\deltaspace{T})$ words in total.
\end{corollary}
\begin{proof}
Each endpoint requires $O(1)$ SA/ISA and LCE queries, of respective worst-case costs $O(\log^{4+\varepsilon}n)$ and $O(\log n)$~\cite{KempaKociumaka2023}. 
The claim follows from \cref{thm:generic}.
\end{proof}

\begin{figure}[t]
  \centering
  \includegraphics{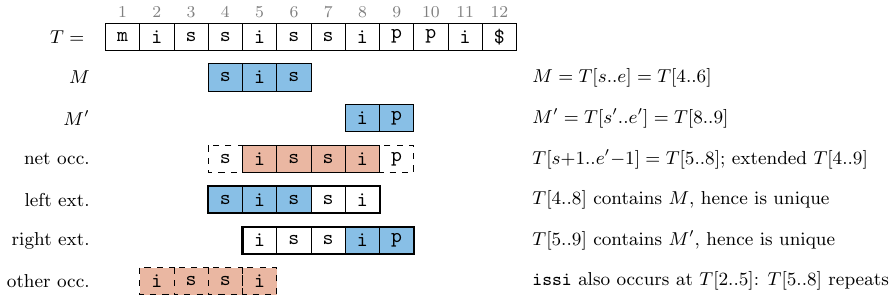}
  \caption{The consecutive MUSs $\str{sis}$ and $\str{ip}$ delimit the net occurrence $T[5..8]=\str{issi}$ and its extension $T[4..9]$ (\cref{lem:net}).}
  \label{fig:netocc}
\end{figure}

\section{Net Occurrences}\label{sec:net}

Following Mieno and Inenaga~\cite{MienoInenaga2025}, a fragment $T[i..j]$ with $2\le i\le j+1\le n$ is a \emph{net occurrence} if it is repeating while both of its one-letter extensions $T[i-1..j]$ and $T[i..j+1]$ are unique.\footnote{With our convention that the empty fragment is repeating, the empty fragment $T[i..i-1]$ is a net occurrence exactly when $T[i-1..i-1]$ and $T[i..i]$ are adjacent MUSs of length one. Excluding this case, if desired, changes nothing below.}
The fragment $T[i-1..j+1]$ is then the corresponding \emph{extended net occurrence}.
Net occurrences are dual to MUSs: every proper extension is unique, rather than every proper subfragment repeating.
For nonempty internal occurrences, they coincide with the maximum repeats of Ilie and Smyth~\cite{IlieSmyth2011}, whose definition also allows text-boundary occurrences.

\begin{example}
The text \str{mississippi\$} has five net occurrences: $\str{issi}=T[2..5]$ and $T[5..8]$, $\str{p}=T[9..9]$ and $T[10..10]$, and $\str{i}=T[11..11]$.
\end{example}

\begin{lemma}[\cite{IlieSmyth2011},{\cite[Lemma~16 and Theorem~18]{MienoInenaga2025}}]\label[lemma]{lem:net}
Let $[s..e]$ and $[s'..e']$ be consecutive MUSs in the order of \cref{lem:witness}, that is, $s<s'$ and no MUS starts strictly between $s$ and~$s'$.
Then the fragment $T[s..e']$ is an extended net occurrence, and every extended net occurrence arises in this way from exactly one pair of consecutive MUSs.
The associated net occurrence $T[s+1..e'-1]$ is obtained by deleting the two outer letters.
\end{lemma}

\Cref{fig:netocc} illustrates the construction; net occurrences are the inner corners in \cref{fig:staircase}.

\begin{corollary}[Net occurrences]\label[corollary]{cor:net}
Once we have processed all MUSs from left to right, we can obtain all net occurrences and extended net occurrences with $O(1)$ additional time per reported MUS and $O(1)$ additional words.
Consequently, the BWT-run, grammar-oracle, and $\delta$-optimal bounds above all carry over unchanged up to the output term.
\end{corollary}

\begin{proof}
  The claim is immediate from \cref{lem:net}: 
  each new MUS is paired with its predecessor in constant time.
\end{proof}

\section{Open Problems}\label{sec:discussion}

We wonder whether we can shave off the logarithmic factors in the time complexities of \cref{thm:rlbwt-preprocess}.
For the grammar approach, it remains open to answer internal-fragment uniqueness queries in polylogarithmic time using $O(g\,\mathrm{polylog}\,n)$ or even $O(g)$ space.

\appendix
\section{Notation}\label{app:notation}

Every symbol below has a single meaning throughout the paper.
The letters $\mathtt{x}$ and $\mathtt{y}$ of the running example in \cref{sec:preprocessing}, and the labels $\zeta_1,\zeta_2$ of \cref{fig:phase}, are not variables.

\begin{center}
\footnotesize
\begin{tabular}{@{}p{0.24\textwidth}p{0.52\textwidth}l@{}}
\toprule
symbol & meaning & introduced\\
\midrule
\multicolumn{3}{@{}l}{\emph{Text and positions}}\\
$T$, $n$ & text ending with the unique end-marker $\$$, its length & \cref{sec:prelim}\\
$\sigma$ & alphabet size & \cref{sec:prelim}\\
$c$ & a letter & \cref{sec:tradeoffs}\\
$i,j$ ($i',j',i_1,i_2,j_A,j_B$) & positions in $T$ & \cref{sec:prelim}\\
$\rev(T)$ & reversed text $T[n-1]\cdots T[1]\,\$$ & \cref{sec:prelim}\\
\midrule
\multicolumn{3}{@{}l}{\emph{Minimal unique substrings}}\\
$s$, $e$ ($s'$, $e'$) & start and end of a MUS & \cref{sec:prelim}\\
$M$ ($M'$) & a MUS $[s..e]$ & \cref{sec:tradeoffs}\\
$k$ & number of MUSs & \cref{sec:prelim}\\
$R(i)$, $L(j)$ & endpoint maps & \cref{sec:staircase}\\
$t_R$ & time to evaluate $R$ and $L$ & \cref{sec:staircase}\\
\midrule
\multicolumn{3}{@{}l}{\emph{Index structures}}\\
$\SA$, $\ISA$, $\BWT$ & suffix array, its inverse, Burrows--Wheeler transform & \cref{sec:prelim}\\
$\LCE$, $\PLCP$ & longest common extension, permuted LCP array & \cref{sec:prelim}\\
$\LCP$ & LCP array & \cref{sec:movestructures}\\
$\Phi$, $\PhiInv$ & lexicographic predecessor and successor & \cref{sec:prelim}\\
$\LF$, $\FL$, $F$ & LF mapping, its inverse, first column & \cref{sec:fl}\\
$q$ & row of the suffix array or BWT & \cref{sec:prelim}\\
$r$ & number of BWT runs & \cref{sec:prelim}\\
$[u..b]$ & upper and bottom row of a BWT run & \cref{sec:movestructures}\\
$D_T(i)$ & longest common prefix with a lexicographic neighbor & \cref{sec:prelim}\\
$A(i)$, $B(i)$ & $\PLCP[i]$ and $\PLCP[\PhiInv(i)]$ & \cref{sec:movestructures}\\
$\mathcal A$, $\mathcal B$ & sample lists of $A$ and $B$ & \cref{sec:movestructures}\\
\midrule
\multicolumn{3}{@{}l}{\emph{Breakpoints and LCP samples}}\\
$J=[j..j']$ & refined interval & \cref{sec:move}\\
$\eta_J$ & constant with $D_T(i)=\eta_J-i$ on $J$ & \cref{sec:move}\\
$I=[i_1..i_2]$, $\eta_I$ & interval of the cut, constant with $\PLCP[i]=\eta_I-i$ on $I$ & \cref{sec:samples}\\
$\ell$ & substring length & \cref{sec:prelim}\\
$K_\ell(i)$, $\mathit{cut}_I(\ell)$ & class number, cutoff & \cref{sec:samples}\\
$\lambda$ & value computed by binary lifting & \cref{sec:samples}\\
$\delta(T)$, $\deltaspace{T}$ & repetitiveness measure, $\delta$-optimal space & \cref{sec:prelim}\\
$\varepsilon$ & positive constant in the $\delta$-optimal time bound & \cref{sec:tradeoffs}\\
\midrule
\multicolumn{3}{@{}l}{\emph{Interval exchanges and Rauzy induction}}\\
$\pi$, $d$ & interval exchange of $[1..n]$, its number of pieces & \cref{sec:fl}\\
$m$, $\pi_m$ & domain $[1..m]$, first-return map & \cref{sec:rauzy}\\
$p$ & point of an interval exchange & \cref{sec:rauzy}\\
$\alpha$, $\beta$ & labels; last label in the top and in the bottom order & \cref{sec:fl}\\
$|\alpha|$ & width of the piece labeled $\alpha$ & \cref{sec:fl}\\
$W_\alpha$ & return word & \cref{sec:rauzy}\\
$\mu_\alpha$, $\mathit{pre}_\alpha$ & weight of $W_\alpha$, weight prepended to $W_\alpha$ since the last tie & \cref{sec:marks}\\
$X$, $p_0$, $Y$ & marked points, origin, counted points & \cref{sec:marks}\\
$\tau(p)$, $\nu(p)$, $v(p)$ & steps from $p_0$ to $p$, points of $Y$ passed, prefix weight & \cref{sec:marks}\\
$w$ & width of a piece & \cref{sec:marks}\\
$\gamma$ & winner of a phase & \cref{sec:accel}\\
$Z$, $V$ & labels behind the winner, suffix moved to the front & \cref{sec:accel}\\
$\kappa$ & number of full rotations of $Z$ & \cref{sec:accel}\\
$t$, $z$ & index and number of phases in a block & \cref{sec:accel}\\
\midrule
\multicolumn{3}{@{}l}{\emph{Grammars}}\\
$g$, $g_{\rm rl}$ & grammar size, RLSLP size & \cref{sec:tradeoffs}\\
$N,N_1,N_2$, $\rho$ & nonterminals, run-length exponent & \cref{sec:tradeoffs}\\
$h$ & number of recompression rounds & \cref{sec:tradeoffs}\\
$\Unique(i,j)$, $t_U$, $s_U$ & uniqueness oracle, its query time and space & \cref{sec:tradeoffs}\\
$P$, $Q$ & fragments (internal pattern matching) & \cref{sec:tradeoffs}\\
\bottomrule
\end{tabular}
\end{center}

\end{document}